\documentclass[%
aip,
jap,
amsmath,amssymb,
reprint,
]{revtex4-2}

\usepackage{graphicx}
\usepackage{dcolumn}
\usepackage{bm}
\usepackage[utf8]{inputenc}
\usepackage[T1]{fontenc}
\usepackage{mathptmx}
\usepackage{xcolor}
\usepackage{booktabs}
\usepackage{microtype}
\usepackage{hyperref}

\hypersetup{
colorlinks=true,
linkcolor=blue,
citecolor=blue,
urlcolor=blue
}

\allowdisplaybreaks

\begin{document}

\title{Terahertz-Pulse-Driven Spin Dynamics in a Rashba Quantum-Ring Chain in a Magnetic Field}

\author{A.~Harutyunyan}
\email[Electronic mail: ]{armen.harutyunyan@ysu.am}
\author{M.~Mansouri}
\author{V.~Mughnetsyan}
\author{A.~Kirakosyan}
\affiliation{Department of Condensed Matter Physics, Yerevan State University,
Yerevan, Armenia}
\author{V.~Gudmundsson}
\affiliation{Science Institute, University of Iceland, Dunhaga 3,
IS-107 Reykjavik, Iceland}

\begin{abstract}
Rashba spin-orbit coupling allows picosecond terahertz electric pulses to change the electron spin. We investigate this effect in a periodic chain of planar quantum rings in a
magnetic field perpendicular to the plane of the chain by solving the time-dependent Schr\"odinger equation for a thermal ensemble at 4~K. We consider pulses polarized across ($y$) and along ($x$) the chain.
The $y$-polarized pulse conserves quasi-momentum $\hbar k$ along the chain, and its carrier frequency is set by the transition from the lowest to the third miniband at $k=0$. The $x$-polarized pulse couples states with
different $k$ and has no single resonant transition, so we use the same pulse rotated by $90^\circ$. A $y$-polarized pulse leaves $\langle \sigma_z \rangle$ at zero at $B=0$ and
produces oscillations without a sustained change at 2.5~T. At 5~T and 10~T, $\langle \sigma_z \rangle$ stays reduced until the end of the simulation. The largest reduction, about one
third of the initial polarization, occurs at the miniband node at 5~T, when the occupied minibands are nearly flat and the pulse is longest. For two pulses centered 10~ps apart,
changing the phase of the second pulse from $0$ to $\pi$ increases the reduction at 5~T. At 2.5~T and 10~T, when the pulses are
well separated, the phase has little effect. At 10~T, coherent spin precession survives. An $x$-polarized pulse changes $\langle \sigma_z \rangle$ by at most 3\%
of its initial value. These results show that terahertz pulses can control the spin polarization of a quantum-ring chain on picosecond timescales.
\end{abstract}

\maketitle

\section{\label{sec:introduction}Introduction}

In semiconductor nanostructures, spin-orbit coupling allows an
oscillating electric field to induce coherent spin dynamics through
electric-dipole spin resonance (EDSR).\cite{golovach2006electric,nowack2007coherent,liu2018spin} Because the field
reaches the spin only indirectly, via the orbital motion, the
efficiency of EDSR depends on the ratios of the Zeeman, cyclotron
and confinement frequencies, as shown for gate-driven quantum wells
in a tilted magnetic field.\cite{rashba2003orbital} Coherent driving of
single electron spins, first by magnetic resonance in quantum dots
\cite{koppens2006driven,hanson2007spins} and then electrically in quantum
dots \cite{nowack2007coherent} and nanowires,\cite{nadjperge2010spin}
has made electric spin control a central tool for spin qubits. Teske \textit{et al.} proposed driving EDSR in a double quantum dot in
the strong-driving regime.\cite{teske2022flopping} Simulations show that the driven spin dynamics is often not a simple
two-level resonance, because other states take part. In quantum dots,
weak resonances also appear at $1/2$ or $1/3$ of the transition
frequency, and the symmetry of the states decides which of them occur.\cite{osika2013simulations} For a donor in a nanowire, coupling to
continuum states makes the spin-flip time depend strongly and
nonlinearly on the field amplitude.\cite{khomitsky2019electric} A
resonant drive is not even necessary: an elliptically polarized field
far above the Larmor frequency produces complete Rabi oscillations,
as proposed for electrically driven spin-orbit qubits.\cite{kolok2026ring} Spin-orbit coupling also shapes the
optical response: the Rashba term leaves clear signatures in the
optical and magneto-optical spectra of quantum dots
\cite{kushwaha2008magneto,kria2022rashba} and of two-dimensional
semiconductors.\cite{sercel2023unique}

Quantum rings are well suited for electric spin control. A magnetic
flux through the ring adds the Aharonov-Bohm phase to the electron
states, so the current through a ring oscillates as the magnetic field
is changed.\cite{kotimaki2010aharonov,dmitriev2010aharonov} In HgTe
rings, the phase of these oscillations was observed to change with the
Rashba coupling strength.\cite{konig2006direct} In a chain of rings,
the Rashba coupling increases the equilibrium out-of-plane
($z$-component) net spin magnetization.\cite{harutyunyan2027rashba} Pulse-driven charge and spin
dynamics in low-dimensional systems, including rings, is reviewed in
Ref.~\cite{moskalenko2017charge}.
A sequence of circularly polarized laser pulses, each raising the total
angular momentum of the electrons by one unit, can put the ring into a
state with a strong current, whose magnetic field can be used to
control a nearby spin.\cite{pershin2005laser} Matos-Abiague and Berakdar showed that a single linearly
polarized, time-asymmetric picosecond pulse polarizes the charge in a
ring but creates no current; to create a charge current without a
magnetic field, a second pulse polarized perpendicular to the first can
be applied after a delay, and the delay and pulse strengths set the
size and direction of the current.\cite{matosabiague2005photoinduced}
A follow-up study found that the charge polarization left by one such
pulse repeatedly collapses and revives. A second pulse pair, applied
during a collapse, cancels the current in less than a picosecond;
switching the current on and off in this way produces short magnetic
pulses.\cite{moskalenko2006revivals} Refs.~\cite{matosabiague2005photoinduced,moskalenko2006revivals}
did not include spin-orbit coupling; with it, the same kind of pulse
shifts the electron density in the ring and creates a nonequilibrium
charge and spin polarization.\cite{zhu2008photoinduced}

With spin-orbit coupling, the delay, phase, and polarization of the
pulses also control spin-dependent currents. Extending Ref.~\cite{zhu2008photoinduced} to two
time-delayed pulses polarized along perpendicular axes, Zhu and
Berakdar showed that in a Rashba ring the delay and the pulse strengths
control the charge and spin-dependent currents.\cite{zhu2009electromagnetic} For
a single terahertz (THz) pulse made of two components with different
frequencies and different spatial patterns on the ring, Ni\c{t}\u{a}
\textit{et al.} showed that the angle between the patterns controls
the currents: in a Rashba ring
it can suppress the charge current while the spin current is maximal
or minimal,\cite{nita2011nonadiabatic} and with both Rashba and
Dresselhaus coupling it selects which type of charge and spin current
oscillation is induced and changes the size of the currents.\cite{nita2012persistent} In such a ring, the
polarization direction of a linearly polarized pulse sets the
amplitude of the induced currents.\cite{nita2012nonadiabatic}

Strong, periodic or shaped driving offers further routes to control in rings.
Time-dependent Rashba coupling produces spintronic Rabi oscillations,\cite{foldi2009quantum} and a strongly driven Rashba ring in an
in-plane static electric field radiates at its Rabi frequency in the
THz range.\cite{sharifisedeh2019terahertz} THz pulses
shaped by optimal-control theory transfer the ring electron to a chosen
target state faster and with higher occupation than a resonant
circularly polarized $\pi$ pulse,\cite{rasanen2007optimal} and an off-resonant dressing field changes the effective electron mass and adds a spin-orbit term in a quantum ring with Rashba spin-orbit coupling.\cite{kozin2018quantum}
Time-dependent fields also control transport through rings. Two
microwave fields pumping a Rashba ring with two embedded quantum dots
create a spin-polarized current whose size and direction can be
controlled by the phase difference between the fields, among other
parameters.\cite{zhang2011spin} In a
spin-orbit-coupled ring in a photon cavity, linearly polarized cavity
photons change the charge and spin currents,\cite{arnold2014effects} which were computed with a non-Markovian
master equation developed for transport through a cavity.\cite{gudmundsson2012time} Related time-dependent
transport phenomena are reviewed in
Refs.~\cite{platero2004photon,kohler2005driven,acciai2025quantum}, and
ultrafast spin dynamics in solids has been addressed from first
principles.\cite{xu2021abinitio}

Periodic arrays add miniband physics to this picture. Khomitsky showed that in a one-dimensional
superlattice with Rashba coupling, THz radiation that drives
transitions between minibands excites a spin density whose
distribution within the cell depends on the Fermi level and on the
intensity and polarization of the radiation.\cite{khomitsky2008manipulating} In a two-dimensional superlattice with spin-orbit coupling in a high
magnetic field, the conductivity induced by THz radiation peaks
at transitions between spin-split magnetic subbands. The radiation
also makes the electron spin density nonuniform: its direction and
size change from point to point within each superlattice cell.\cite{perov2010terahertz}
Coherent electron dynamics in
semiconductor superlattices includes Bloch oscillations
\cite{bouchard1995bloch} and transient miniband
transport,\cite{ihara2012quenching} and Bloch oscillations can be
controlled by shaping the exciting pulses.\cite{fanciulli2005coherent} Coherent wave-packet
oscillations \cite{leo1991coherent} show that ultrashort pulses
create coherent superpositions and resolve their dynamics in time.
Periodic arrays of quantum rings and dots have been studied in our
earlier work: Rashba splitting of Dirac points in quantum-dot artificial graphene,\cite{mughnetsyan2019rashba} the spin configuration of ring arrays
coupled to cavity photons,\cite{gudmundsson2025spin} and the
collapse of the lowest minibands into nodes at specific magnetic
fields, which governs the magneto-optical and transport properties.\cite{mansoury2022signature,harutyunyan2025magneto,harutyunyan2027rashba}

Here we study electric spin control in a periodic chain of planar
quantum-ring confinement cells with Rashba spin-orbit coupling and
a perpendicular magnetic field. The electrons, one per ring,
occupy the two lowest minibands according to the Fermi-Dirac distribution,
so the observable spin response is a thermal average over all
occupied $(j,k)$ states. We concentrate on a picosecond THz
pulse polarized across the chain ($y$-polarized), which conserves the
quasi-momentum $\hbar k$ and whose carrier frequency is set to the
transition from the lowest miniband ($j=0$) to the third miniband ($j=2$) at $k=0$.  The corresponding transition energy is much larger than the small gap between minibands $0$ and $1$, which carry opposite spin for $B>0$. The spin responds through the Rashba coupling, which mixes spin up and spin down in every miniband. To see how the response depends on the drive direction, we then rotate the same pulse by $90^{\circ}$ so that it is polarized along the chain ($x$-polarized), which couples states with different $k$. We use single pulses and pairs of identical pulses
whose delay is a whole number of carrier periods, so that the
relative phase $\phi$ of the two pulses is well defined, and we
relate the results to the miniband nodes of the chain.

\section{\label{sec:model}Model and Hamiltonian}

\subsection*{Confinement Geometry}

We model a periodic one-dimensional array of planar quantum-ring
confinement cells with spatial period $a$, described by the potential
\begin{equation}
\begin{aligned}
V_{\mathrm{conf}}(x,y) ={}&
V_0 \Big[
v_2 \cos^4(gx/2)e^{-\gamma_2(gy)^2}
\\
&\qquad
- v_1 \cos^2(gx/2)e^{-\gamma_1(gy)^2}
+ v_3(gy)^2
\Big],
\end{aligned}
\label{eq:Vpot}
\end{equation}
where $g = 2 \pi / a$
is the reciprocal-lattice constant. The confinement potential has been introduced in
Ref.~\cite{harutyunyan2025magneto} and combined with Rashba coupling in
Ref.~\cite{harutyunyan2027rashba}. The parameters used here are
representative of $\mathrm{InAs}/\mathrm{Ga}\mathrm{As}$ and
are summarized in Table~\ref{tab:parameters}.

\begin{figure}[tb]
\centering
\includegraphics[width=\linewidth]{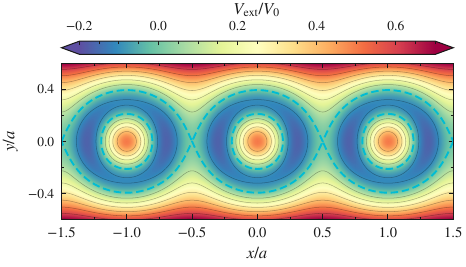}
\caption{
Modulating potential $V_{mathrm{conf}}(x,y)/V_0$ of
Eq.~\eqref{eq:Vpot} along the chain. The dashed cyan contour marks
$V_{mathrm{conf}}=0$ and shows the shape of the confinement cells.
}
\label{fig:potential}
\end{figure}

\subsection*{Single-Particle Hamiltonian}

Including Rashba spin-orbit coupling and a transverse magnetic
field, the single-particle Hamiltonian is
\begin{equation}
H_0 = H_{\rm orb}+H_R+H_Z,
\label{eq:H0split}
\end{equation}
with
\begin{align}
H_{\rm orb}
&=
\frac{(\hat{\mathbf p}+e\mathbf A)^2}{2m^*}
+V_{\rm ext}(x,y),
\label{eq:Horb}
\\
H_R
&=
\frac{\alpha}{\hbar}
\left[
\boldsymbol{\sigma}
\times
(\hat{\mathbf p}+e\mathbf A)
\right]_z,
\label{eq:HR}
\\
H_Z
&=
\frac{1}{2} g_{\rm L}\mu_B B\sigma_z.
\label{eq:HZ}
\end{align}

Here, $\hat{\mathbf p}=-i\hbar\nabla$ is the momentum operator,
$e$ is the elementary charge, $m^*$ is the effective electron
mass, $\boldsymbol{\sigma}=(\sigma_x,\sigma_y,\sigma_z)$ is the
vector of Pauli matrices, $\alpha$ is the Rashba coupling parameter,
$g_{\rm L}$ is the effective Land\'e factor, and $\mu_B$ is the
Bohr magneton. 

Employing the Landau gauge $\mathbf A=(-By,0,0)$
the Rashba interaction becomes
\begin{equation}
H_R
=
\frac{\alpha}{\hbar}
\left[
\sigma_x\hat p_y
-
\sigma_y(\hat p_x-eBy)
\right].
\label{eq:HR-landau}
\end{equation}

For each quasi-momentum $\hbar k$, the stationary eigenvalue problem is
\begin{equation}
H_0|\psi_{j,k}\rangle
=
E_{j,k}|\psi_{j,k}\rangle,
\label{eq:eigenproblem}
\end{equation}
where $j$ labels the stationary eigenstates at a given $k$. The
electric-field interactions are
specified in the Appendix~\ref{sec:tuning-procedure}.

\begin{figure*}[tb]
\centering
\includegraphics[width=1.0\textwidth]{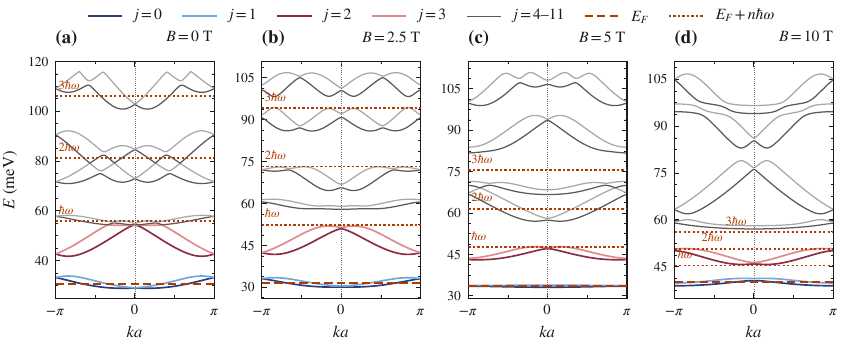}
\caption{
Electronic energy dispersions $E_{j}(k)$ of the lowest $12$ minibands
at (a) $B=0$, (b) $2.5~\mathrm{T}$, (c) $5~\mathrm{T}$, and (d) $10~\mathrm{T}$. Minibands
$j=0,1$ are drawn in two shades of one color (dark: $j=0$, light:
$j=1$), and $j=2,3$ likewise (dark: $j=2$, light: $j=3$); $j=4$-$11$
in gray. Dashed line: Fermi level $E_F$; dotted lines: $E_F+n\hbar\omega$ ($n=1,2,3$) with the carrier
frequency $\omega$ of Table~\ref{tab:drive} at that field. The vertical
scales differ between panels.
}
\label{fig:minibands}
\end{figure*}

\subsection*{\label{sec:td-perturbation}Time-Dependent Driving Field}

The THz pulses add a time-dependent term to the single-particle
Hamiltonian,
\begin{equation}
H(t)=H_0+H'(t),
\qquad
H'(t)=e\,\mathbf E(t)\cdot\mathbf r,
\label{eq:Ht-total}
\end{equation}
where $\mathbf r(x,y)$ is the in-plane electron position and
$\mathbf E(t)$ is the electric field of the pulse. The carrier considered
below has frequencies $\omega/2\pi=1.3$-$6.1~\mathrm{THz}$
(see Table~\ref{tab:drive} in the Appendix~\ref{sec:tuning-procedure}), correspond to vacuum wavelengths of
$50$-$230~\mu\mathrm{m}$, far larger than the chain period
$a=42~\mathrm{nm}$. The field is therefore uniform over many rings,
and its spatial dependence and magnetic component can be neglected
(dipole approximation, length gauge, Eq.~\eqref{eq:Ht-total}).\cite{haug2004quantum}
In the most general form used here, the field is linearly polarized
along the unit vector $\hat{\mathbf e}$ and
consists of Gaussian wave packets with a common carrier frequency
$\omega$ and duration $\tau$,
\begin{equation}
\mathbf E(t)
=
E_0\,\hat{\mathbf e}\sum_{p}A_p
\cos\!\big(\omega(t-t_p)+\phi_p\big)\,
e^{-(t-t_p)^2/(2\tau^2)} .
\label{eq:Et-general}
\end{equation}
A single pulse is one term ($t_1=0$, $A_1=1$, $\phi_1=0$); the
double pulse adds a second term with $t_2=\Delta t$, relative
amplitude $A_2$, and phase $\phi_2=\phi$
[Eqs.~\eqref{eq:HEy-time}, \eqref{eq:HEy-double}, and
\eqref{eq:HEx-time}].

The state is expanded over the stationary states of
Eq.~\eqref{eq:eigenproblem} with the free phases factored out,
\begin{equation}
|\Psi(t)\rangle=\sum_{j,k}c_{j,k}(t)\,e^{-iE_{j,k}t/\hbar}
|\psi_{j,k}\rangle ,
\label{eq:state-expansion}
\end{equation}
so that the amplitudes change only through
$H'(t)$:
\begin{equation}
i\hbar\,\dot c_{j',k'}(t)
=
\sum_{j,k}
\langle\psi_{j',k'}|H'(t)|\psi_{j,k}\rangle\,
e^{i\omega_{j'k',jk} \cdot t}\,
c_{j,k}(t),
\label{eq:eom-general}
\end{equation}
with $\omega_{j'k',jk}=(E_{j',k'}-E_{j,k})/\hbar$. The $y$-polarized pulse does not act on the plane-wave factor $e^{ikx}$ of the
Bloch states, so a $y$-polarized
pulse is diagonal in $k$ and couples only vertical transitions
$j\to j'$ with dipole matrix elements $y_{j'j}(k)$. An $x$-polarized
pulse acts on the plane-wave part and couples different
quasi-momenta, $k\to k'$ (see the Appendix~\ref{sec:tuning-procedure}). Spin
enters only through the Rashba mixing of the stationary states: the
electric field does not act on spin directly, and for $\alpha=0$ the
dipole operator cannot change $\langle\sigma_\mu\rangle$ when the
system starts from thermal equilibrium.

A pulse can therefore drive a transition only if the dipole matrix
element along the pulse polarization is nonzero and the transition energy lies
inside the pulse spectrum, i.e., the range of photon energies
contained in the pulse, given by the Fourier transform of $\mathbf E(t)$.
For a Gaussian pulse of duration $\tau$ the Fourier transform is
again a Gaussian, with its maximum at the carrier photon
energy $\hbar\omega$ [Eq.~\eqref{eq:ft-result}] and full width at half
maximum $\Delta E_{\mathrm{FWHM}}\approx2.355\,\hbar/\tau$
[Eq.~\eqref{eq:fwhm-derivation}]. This is how
$\omega$ and $\tau$ are chosen (Appendix~\ref{sec:tuning-procedure}). For the
double pulse [Fig.~\ref{fig:pulses}(b)], the two pulses are a whole
number of carrier periods apart. At the carrier energy $\hbar\omega$
their contributions add for $\phi=0$; for $\phi=\pi$ the second pulse
oscillates exactly opposite to the first, and the contributions
cancel. How strongly
this changes the drive depends on how long each pulse is compared
with the delay; we return to this in the discussion of the double
pulse (Sec.~\ref{sec:results}).

 This simple picture is used only to explain the selection rules and
  the role of the pulse spectrum. The calculations make no weak-field
  approximation: Eq.~\eqref{eq:eom-general} is integrated numerically
  for each initial state $(j_0,k_0)$ in a
basis truncated to the $20$ lowest stationary states, with a time step
of at most $2~\mathrm{fs}$. The
highest minibands ($16$-$19$) never hold more than $0.6\%$ of the
electrons, which indicates that the truncated basis is sufficient.

\begin{table}[b]
\caption{Parameters of the chain, the material, and the simulations,
used in all calculations.}
\label{tab:parameters}
\begin{ruledtabular}
\begin{tabular}{ll}
Parameter & Value \\
\hline
Confining parameter & $V_0 = 250~\mathrm{meV}$ \\
Chain period & $a = 42~\mathrm{nm}$ \\
Potential shape & $(v_1,v_2,v_3)=(1.0,1.5,0.05)$ \\
& $(\gamma_1,\gamma_2)=(0.15,0.45)$ \\
Effective mass & $m^* = 0.023\,m_0$ \\
Land\'e $g$-factor & $g_{\rm L} = -0.44$ \\
Rashba coupling & $\alpha = 40~\mathrm{meV\,nm}$ \\
Electron density & one electron per ring \\
Temperature & $T = 4~\mathrm{K}$ \\
Pulse amplitude & $E_0 = 6\times10^5~\mathrm{V/m}$ \\
Brillouin-zone sampling & $N_k=201$ $k$-points \\
\end{tabular}
\end{ruledtabular}
\end{table}

\begin{figure}[tb]
\centering
\includegraphics[width=1.0\linewidth]{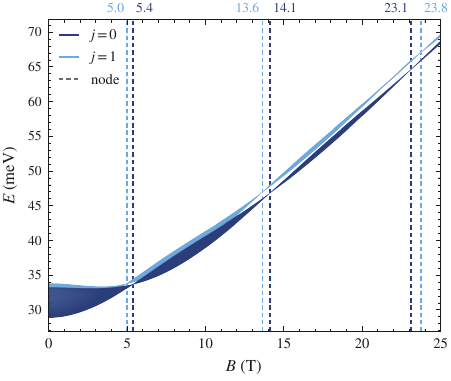}
\caption{
Energies $E_j(k)$ of the two lowest minibands ($j=0,1$) versus $B$ for all
$k$. Dashed lines mark the miniband nodes (values in tesla on top).
}
\label{fig:node}
\end{figure}

\section{\label{sec:results}Results and Discussion}

All results are for
$\alpha=40~\mathrm{meV\,nm}$. All spin quantities shown are thermal
averages $\langle\sigma_\mu (t)\rangle$,
Eq.~\eqref{eq:bloch-vector}: the
time evolution is computed separately for each initial state
$(j_0,k_0)$, and the results are
summed with Fermi-Dirac weights at $T=4~\mathrm{K}$. The Fermi level
is fixed by one electron per ring, counting all minibands of the basis.

\subsection*{\label{sec:results-minibands}Miniband Structure and Thermal Occupation}

With one electron per ring at $T=4~\mathrm{K}$, only minibands $0$ and $1$
are occupied (Fig.~\ref{fig:minibands}):
miniband $0$ holds $66$-$73\%$ of the electrons and miniband $1$ the rest
[Eq.~\eqref{eq:level-occupation}]. At $5~\mathrm{T}$, where both minibands are nearly flat, miniband $1$
lies slightly above $E_F$ (by $0.22$-$0.27~\mathrm{meV}$) and still
holds a third of the electrons because this gap is smaller than
$k_BT$ ($0.34~\mathrm{meV}$). All higher minibands are empty
before the pulse. For $B>0$, minibands $0$ and $1$
carry opposite spin, so the equilibrium polarization
$\langle\sigma_z(t_i)\rangle$ before the pulse is set by their occupation imbalance
(Table~\ref{tab:dpz}). At $B=0$ the mean values of all three spin components are zero before
the pulse.

At $B\approx5~\mathrm{T}$ the two lowest minibands collapse
(Fig.~\ref{fig:node}). This miniband node, reported for the
same chain in
Refs.~\cite{mansoury2022signature,harutyunyan2025magneto,harutyunyan2027rashba},
results from the interplay of the translational and magnetic phases
that an electron acquires between neighboring cells; it is therefore
robust against the spin-orbit
coupling.\cite{harutyunyan2027rashba} For
$\alpha=40~\mathrm{meV\,nm}$ the Rashba coupling moves the nodes of
minibands $0$ and $1$ slightly apart, to $5.0~\mathrm{T}$ (miniband $1$)
and $5.4~\mathrm{T}$ (miniband $0$); further nodes follow near $14~\mathrm{T}$ and
$23~\mathrm{T}$. At $B=5~\mathrm{T}$ minibands
$0$ and $1$ are therefore nearly flat (widths $0.39$ and $0.05~\mathrm{meV}$),
compared with $1.5$-$4.7~\mathrm{meV}$ at $B=0$, $2.5$, and $10~\mathrm{T}$.

\subsection*{\label{sec:results-single}Single $y$-Polarized Pulse}

\begin{figure}[tb]
\centering
\includegraphics[width=1.0\linewidth]{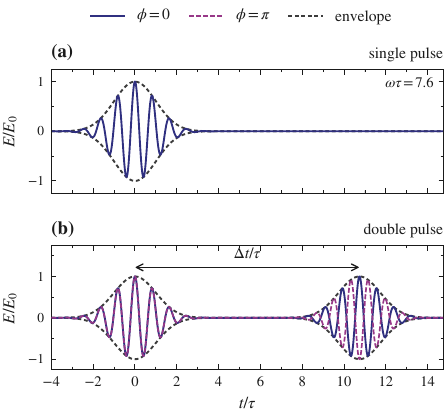}
\caption{
Driving field $E(t)/E_0$ versus the dimensionless time $t/\tau$.
(a) Single Gaussian pulse [Eq.~\eqref{eq:HEy-time}].
(b) Double pulse [Eq.~\eqref{eq:HEy-double}] with equal amplitudes
and relative phase $\phi=0$ (solid) and $\phi=\pi$ (dashed); the
delay $\Delta t=2\pi n/\omega$ is a whole number of carrier periods. Dashed gray
lines show the Gaussian envelopes. Shown for $B=10~\mathrm{T}$
($\omega\tau=7.6$, $\Delta t/\tau=10.7$); at the other fields only
$\omega\tau$ and $\Delta t/\tau$ differ (Table~\ref{tab:drive}).
}
\label{fig:pulses}
\end{figure}
The driving pulses are shown in Fig.~\ref{fig:pulses}.
\begin{figure*}[p]
\centering
\includegraphics[width=\textwidth]{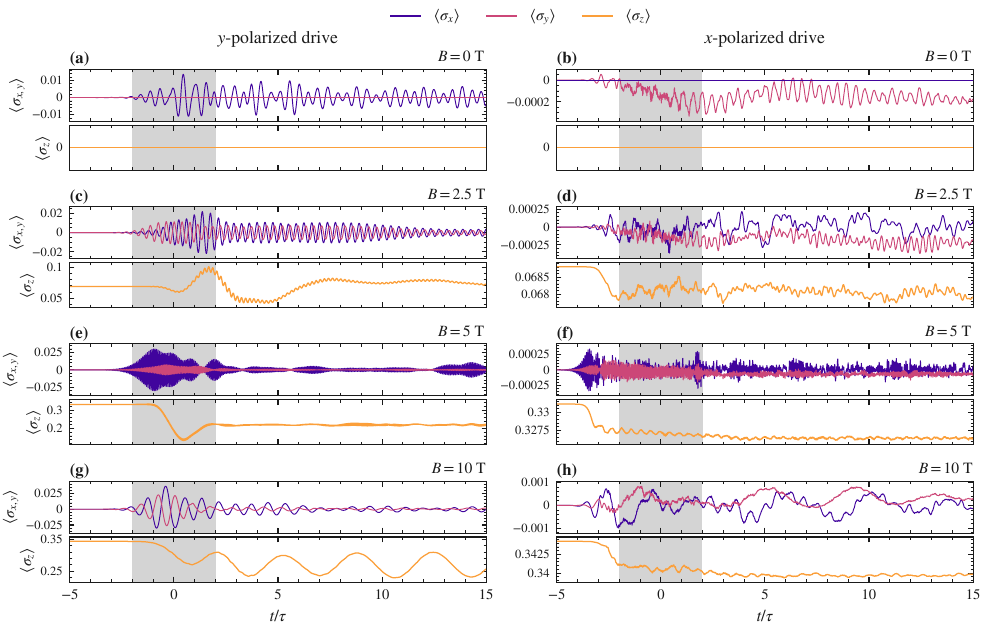}
\caption{
Spin dynamics under a single THz pulse for $\alpha=40~\mathrm{meV\,nm}$
and $T=4~\mathrm{K}$. Left column (a, c, e, g): $y$-polarized
drive; right column (b, d, f, h): $x$-polarized
drive. Rows correspond to $B=0$, $2.5$~T, $5$~T, and
$10$~T. Each panel shows the thermally averaged spin
components $\langle\sigma_x\rangle$ and $\langle\sigma_y\rangle$
(upper strip) and $\langle\sigma_z\rangle$
(lower strip) versus the dimensionless time $t/\tau$; each strip has
its own vertical scale. Shaded regions mark where the pulse envelope
exceeds $e^{-2}$ of its maximum. The pulse amplitude is
$E_0=6\times10^5~\mathrm{V/m}$; the carrier frequency $\omega$ and the
duration $\tau$ are listed in Table~\ref{tab:drive}.
}
\label{fig:averaged_k}
\end{figure*}

\begin{figure*}[p]
\centering
\includegraphics[width=0.8\textwidth]{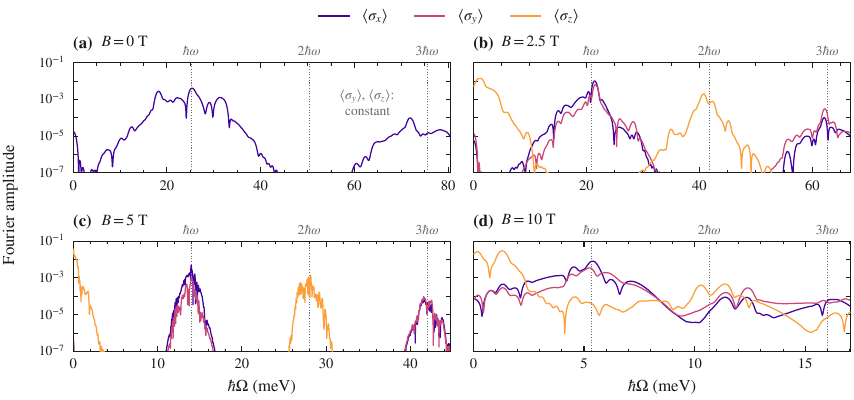}
\caption{
$y$-polarized drive, single pulse: Fourier amplitude spectra of the
thermally averaged spin components $\langle\sigma_x\rangle$,
$\langle\sigma_y\rangle$, and $\langle\sigma_z\rangle$ for the pulse
of Fig.~\ref{fig:averaged_k}(a, c, e, g), at (a) $B=0$, (b) $2.5\mathrm{T}$, (c) $5\mathrm{T}$, and
(d) $10~\mathrm{T}$. Each spectrum is taken over the whole simulated
time (mean subtracted, Hann window). Dotted lines mark $n\hbar\omega$
($n=1,2,3$) for the carrier frequency of Table~\ref{tab:drive}. At
$B=0$, $\langle\sigma_y\rangle$ and $\langle\sigma_z\rangle$ are
constant and are not shown.
}
\label{fig:spectra}
\end{figure*}

Figure~\ref{fig:averaged_k} shows the response to a single pulse
for both polarizations; this subsection discusses the $y$-polarized
drive.

\emph{Rashba-mediated spin driving.} The $y$-polarized pulse makes the
electron oscillate across the chain, so $\hat p_y$ oscillates at the
carrier frequency, and the term $\sigma_x\hat p_y$ of
Eq.~\eqref{eq:HR-landau} turns this into an oscillation of the spin.
This oscillation is not a numerical effect: it remains when the $y$
grid used for the matrix elements is refined from $100$ to $2000$
points on $-3a\le y\le3a$. For $B>0$,
$\langle\sigma_x\rangle$ and $\langle\sigma_y\rangle$ oscillate at the carrier
frequency; their spectra show peaks near
$\hbar\omega$ (Fig.~\ref{fig:spectra}). Even at $B=0$ the pulse produces an
oscillating $\langle\sigma_x\rangle$ (an
oscillating $\langle\sigma_y\rangle$ for the $x$-polarized drive), while
$\langle\sigma_y\rangle$ ($\langle\sigma_x\rangle$ for the $x$-polarized drive) and $\langle\sigma_z\rangle$ remain zero.

\emph{Response of $\langle\sigma_z\rangle$.} $\langle\sigma_z\rangle$ does not follow the
carrier oscillation; it changes slowly [Figs.~\ref{fig:averaged_k}(c),
\ref{fig:averaged_k}(e), and \ref{fig:averaged_k}(g)]. Small fast
oscillations at twice the carrier frequency, with an amplitude of
about $0.005$, ride on top of this slow change. The spectrum of
$\langle\sigma_z\rangle$ [Figs.~\ref{fig:spectra}(b) and
\ref{fig:spectra}(c)] shows the same two parts. Its slow change gives
most of the spectral weight near zero energy, well below $\hbar\omega$,
and the fast oscillations give a small peak at $2\hbar\omega$; there
is no peak at $\hbar\omega$. At $10~\mathrm{T}$ the slow part is
dominated by the precession at about $1.2~\mathrm{meV}$ discussed
below [Fig.~\ref{fig:spectra}(d)].

\emph{Excited minibands.} The pulse moves electrons out of minibands
$0$ and $1$, and their spin changes with them. At $2.5$~T and
$10~\mathrm{T}$ most of them go to minibands $2$ and $3$, but at
$2.5~\mathrm{T}$ a small part climbs up to miniband $10$. At
$5~\mathrm{T}$ minibands $2$-$5$ receive similar shares, and up to
$16\%$ of the electrons leave minibands $0$-$3$ during the pulse.  At $B=0$ the pulse drives the electrons up a ladder of minibands spaced by about $\hbar\omega$ [Fig.~\ref{fig:minibands}(a)], up to miniband $11$, and minibands $0$ and $1$ keep only $2\%$ at the maximum of the excitation ($t\approx0.2\tau$, just after the pulse peak).

\emph{Lasting change and thermal cancellation.} At $5~\mathrm{T}$ and
$10~\mathrm{T}$, $\langle\sigma_z\rangle$ stays lower after the pulse:
$0.33\to0.22$ and $0.34\to0.27$. Electrons in minibands $0$ and $1$
lose part of their spin polarization. Because minibands $0$ and $1$
carry opposite spin, the two losses change $\langle\sigma_z\rangle$ in
opposite directions and partly cancel. At $5$ and $10~\mathrm{T}$ miniband $0$ loses more, so
$\langle\sigma_z\rangle$ decreases; at $2.5~\mathrm{T}$ the two losses are
nearly equal and cancel. After the pulse $\langle\sigma_z\rangle$ oscillates
between about $0.04$ and $0.08$ [Fig.~\ref{fig:averaged_k}(c)], but its
mean stays at the initial value $0.069$ ($\Delta\langle\sigma_z\rangle=+0.001$,
Table~\ref{tab:dpz}).

\emph{Miniband node ($5~\mathrm{T}$).} The largest lasting
change of the polarization occurs at $B=5~\mathrm{T}$, where the
two lowest minibands are flat. Because the pulse duration is matched to the
width of the lowest miniband (the Appendix~\ref{sec:matched-duration}),
the collapse of the lowest miniband at the node yields a long, spectrally
narrow pulse: its duration $\tau=4.0~\mathrm{ps}$
contains many carrier periods, compared with only a few at the other
fields. Here the pulse leaves the largest and steadiest
drop: $\langle\sigma_z\rangle$ settles within a few picoseconds to a value
that persists until the end of the simulation
[Fig.~\ref{fig:averaged_k}(e)]. The node thus enters
twice, through the flat minibands and through the longer pulse it
implies. Both follow from one simple rule for choosing the pulse:
carrier set at $k=0$ and duration matched to the width of the lowest
miniband. With this rule, the miniband node is the field at which a
single pulse changes the spin polarization most and most steadily.

 \emph{Spin precession ($10~\mathrm{T}$).} After the pulse,
$\langle\sigma_z\rangle$ at $10~\mathrm{T}$ oscillates with a period of about $3.4~\mathrm{ps}$ [Fig.~\ref{fig:averaged_k}(g)], which gives a
peak near $1.2~\mathrm{meV}$ in its spectrum
[Fig.~\ref{fig:spectra}(d)]. This matches the largest spin splitting
$E_{1,k}-E_{0,k}=1.23~\mathrm{meV}$. Each $k$ oscillates at its own 
frequency, set by its splitting, and oscillations at different
frequencies cancel in the average over $k$. Here, however, a quarter of
the $k$ points have almost the same splitting
($1.18$-$1.23~\mathrm{meV}$); they oscillate together, so the
oscillation remains visible in the thermal average.

\subsection*{\label{sec:results-double}Double $y$-Polarized Pulse and Phase Control}

\begin{figure*}[tbp]
\centering
\includegraphics[width=\textwidth]{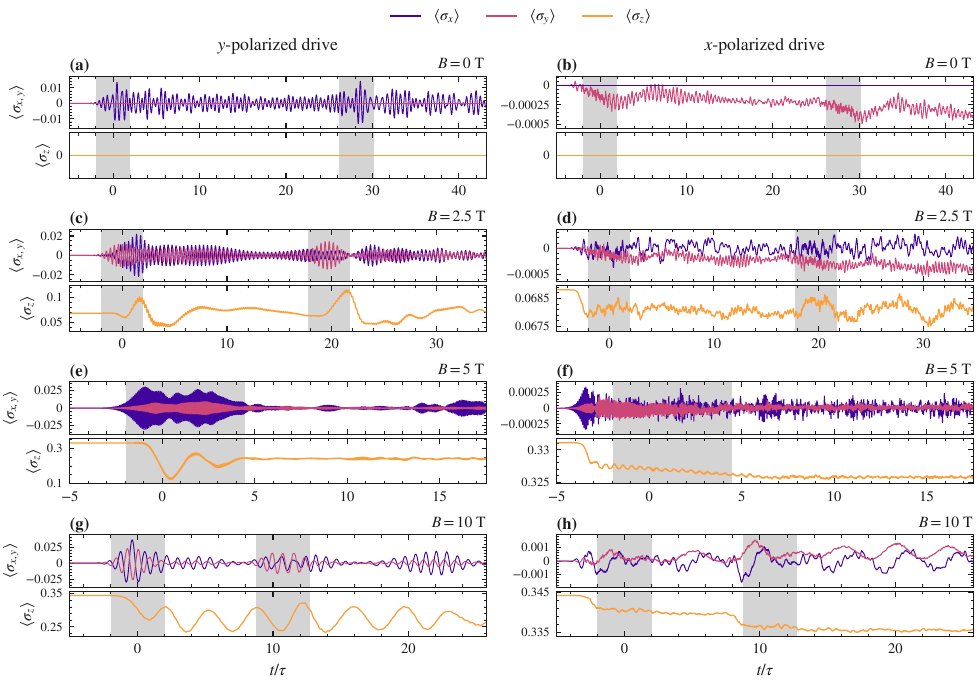}
\caption{
Spin dynamics under a double pulse with relative phase $\phi=0$
[Eq.~\eqref{eq:HEy-double} and its $x$-polarized counterpart]: two
identical Gaussian pulses ($A_2=1$) separated by a whole number $n$
of carrier periods, $\Delta t=2\pi n/\omega$, with $n=61$, $51$, $34$, and $13$
($\Delta t\approx10~\mathrm{ps}$; $\Delta t/\tau=28.1$, $19.7$,
$2.5$, and $10.7$) at $B=0$, $2.5\mathrm{T}$, $5\mathrm{T}$, and $10~\mathrm{T}$.
Layout, parameters, and shading as in Fig.~\ref{fig:averaged_k}; the
horizontal axis of each row covers $-5\le t/\tau\le\Delta t/\tau+15$.
At $B=5~\mathrm{T}$ the pulses overlap ($\Delta t<6\tau$) and their
shaded regions merge.
}
\label{fig:dp_averaged_k}
\end{figure*}

\begin{figure*}[tbp]
\centering
\includegraphics[width=0.9\textwidth]{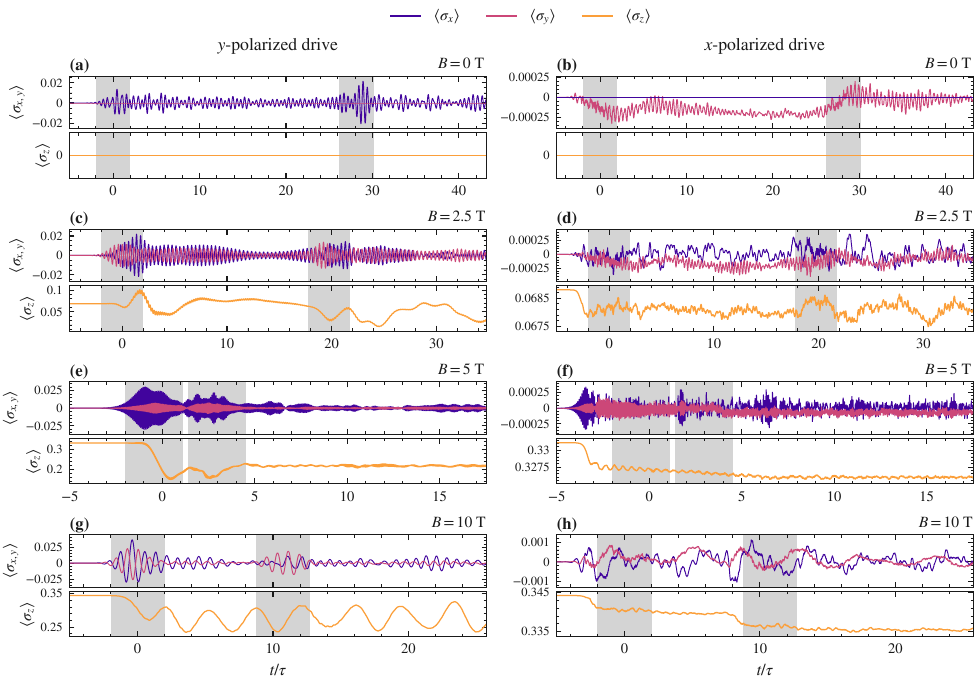}
\caption{
Same as Fig.~\ref{fig:dp_averaged_k} for the opposite relative phase,
$\phi=\pi$: the carrier of the second pulse is inverted with respect to
the first [Fig.~\ref{fig:pulses}(b)], while the envelopes, the delays,
and all other parameters are identical.
}
\label{fig:dp_averaged_k_pi}
\end{figure*}

The double-pulse sequence of Eq.~\eqref{eq:HEy-double} consists of
two identical pulses with the carrier frequency and duration shown in
Table~\ref{tab:drive}, equal amplitudes ($A_2=1$), and a delay equal
to a whole number of carrier periods, $\Delta t=2\pi n/\omega\approx10~\mathrm{ps}$,
so that $\phi$ is the true phase difference between the two carriers.
The same delay is used at all fields. It separates the pulses at $0$,
$2.5~\mathrm{T}$, and $10~\mathrm{T}$ ($\Delta t/ \tau=11$-$28$), but not at
$5~\mathrm{T}$: there the matched duration is $\tau=4.0~\mathrm{ps}$,
so $\Delta t=2.5\,\tau$ and the two pulses overlap.
Figures~\ref{fig:dp_averaged_k} and \ref{fig:dp_averaged_k_pi} show
the response for $\phi=0$ and $\phi=\pi$, respectively.

\begin{figure*}[tbp]
\centering
\includegraphics[width=0.95\textwidth]{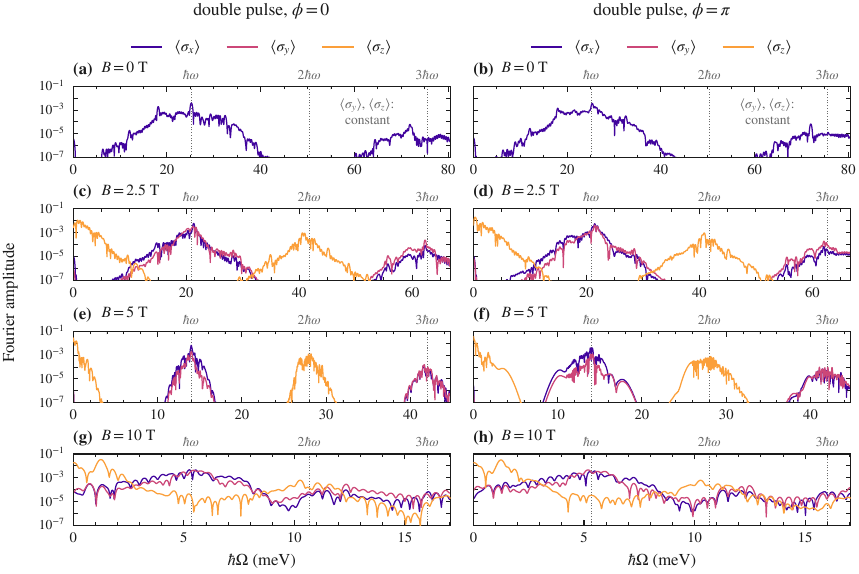}
\caption{
$y$-polarized drive, double pulse: Fourier amplitude spectra of
$\langle\sigma_x\rangle$, $\langle\sigma_y\rangle$, and
$\langle\sigma_z\rangle$ for $\phi=0$ (left column) and $\phi=\pi$
(right column) at $B=0$, $2.5$~T, $5$~T, and $10$~T (rows),
computed as in Fig.~\ref{fig:spectra}. Dotted lines mark
$n\hbar\omega$ ($n=1,2,3$). At $B=0$, $\langle\sigma_y\rangle$ and
$\langle\sigma_z\rangle$ are constant and are not shown.
}
\label{fig:dp_spectra}
\end{figure*}

\begin{table}[tb]
\caption{Change of the spin polarization along the field caused by
the pulses, $\Delta\langle\sigma_z\rangle$: the mean of $\langle\sigma_z\rangle$ after the
pulses minus its value before them. Negative values mean that the
pulses reduce the polarization. The mean is taken from $3\tau$ after
the center of the last pulse to the end of the simulation ($6~\mathrm{ps}$, $48~\mathrm{ps}$,
and $11~\mathrm{ps}$ at $2.5$~T, $5$~T, and $10~\mathrm{T}$). At $B=0$ all
values are zero.}
\label{tab:dpz}
\begin{ruledtabular}
\begin{tabular}{lccccccc}
 & & \multicolumn{3}{c}{$y$ drive} & \multicolumn{3}{c}{$x$ drive} \\
\cline{3-5}\cline{6-8}
 & $\langle\sigma_z\rangle$ & single & \multicolumn{2}{c}{double pulse} & single & \multicolumn{2}{c}{double pulse} \\
\cline{4-5}\cline{7-8}
$B$ (T) & before & pulse & $\phi=0$ & $\phi=\pi$ & pulse & $\phi=0$ & $\phi=\pi$ \\
\hline
$2.5$\footnotemark[1] & $0.07$ & $+0.001$ & $-0.005$ & $-0.023$ & $-0.001$ & $-0.001$ & $-0.001$ \\
$5$                   & $0.33$ & $-0.111$ & $-0.089$ & $-0.113$ & $-0.005$ & $-0.005$ & $-0.005$ \\
$10$\footnotemark[1]  & $0.34$ & $-0.078$ & $-0.071$ & $-0.068$ & $-0.005$ & $-0.009$ & $-0.009$ \\
\end{tabular}
\end{ruledtabular}
\footnotetext[1]{For the $y$-polarized drive, $\langle\sigma_z\rangle$ still oscillates
after the pulses, by $\pm0.02$-$0.05$ around this mean.}
\end{table}

Table~\ref{tab:dpz} summarizes the lasting change of the polarization
for all pulse sequences. For the $y$-polarized drive the relative phase $\phi$
has a clear effect at $5~\mathrm{T}$, where the pulses overlap, and
only a trend at $2.5~\mathrm{T}$ and almost none at $10~\mathrm{T}$,
where they are well separated. On the energy scale of
Fig.~\ref{fig:dp_spectra} the spectra show the same main peaks as for
the single pulse (Fig.~\ref{fig:spectra}), for both phases, including
the precession peak near $1.2~\mathrm{meV}$ at $10~\mathrm{T}$.

\emph{Miniband node ($5~\mathrm{T}$).} After the pulses $\langle\sigma_z\rangle$ settles within a few picoseconds to a constant value [Figs.~\ref{fig:dp_averaged_k}(e) and \ref{fig:dp_averaged_k_pi}(e)], and the phase has a clear effect: with $\phi=\pi$ the double pulse lowers $\langle\sigma_z\rangle$ by $0.113$, about as much as a single pulse ($0.111$), whereas with $\phi=0$ it lowers it by only $0.089$. Here the two pulses overlap [merged shading in Figs.~\ref{fig:dp_averaged_k}(e) and \ref{fig:dp_averaged_k_pi}(e)], so they act as one shaped pulse; with $\phi=\pi$ its second half has an inverted carrier [Fig.~\ref{fig:pulses}(b)].

  \emph{Phase dependence ($2.5~\mathrm{T}$).} Here $\phi=\pi$ lowers
  $\langle\sigma_z\rangle$ more than $\phi=0$ ($-0.023$ vs.\ $-0.005$).
  The difference, about $0.02$, is comparable to the oscillations of
  $\langle\sigma_z\rangle$ that remain after the pulses
  ($\pm0.02$-$0.03$), so the phase dependence at $2.5~\mathrm{T}$ is
  only a trend.

\emph{Spin precession ($10~\mathrm{T}$).} After the second pulse
$\langle\sigma_z\rangle$ keeps precessing as after a single pulse. The phase
changes the precession amplitude slightly ($\pm0.039$ for $\phi=0$,
$\pm0.045$ for $\phi=\pi$) but hardly its mean. The lasting change is
therefore nearly independent of the phase and slightly smaller than
for a single pulse.

\emph{Zero field.} At $B=0$, $\langle\sigma_y\rangle$ and $\langle\sigma_z\rangle$
remain zero for both phases. The oscillation of $\langle\sigma_x\rangle$
excited by the second pulse adds to the one left by the first: its
largest value is $0.021$ for $\phi=\pi$, compared with $0.014$ for
$\phi=0$ and for a single pulse. The second pulse thus interferes
with the spin oscillation that persists after the first.

\subsection*{\label{sec:results-x}$x$-Polarized Pulses and Comparison}

The $x$-polarized runs use exactly the pulses of the $y$-polarized
drive: the same amplitude $E_0$, carrier frequency $\omega$, width
$\tau$, delay $\Delta t$, and phases $\phi$
(Table~\ref{tab:drive}); only the polarization is rotated by
$90^{\circ}$. The comparison below therefore
answers a specific question: how the response changes when the
polarization of a given pulse is rotated. The
  $x$-polarized drive couples states with different $k$
  [Eq.~\eqref{eq:eom-x}], so it has no single transition to tune to.

\emph{Response to the same pulse.} With identical pulses, the $x$-polarized drive changes $\langle\sigma_z\rangle$ far less than the $y$-polarized one (right columns of Figs.~\ref{fig:averaged_k},
 \ref{fig:dp_averaged_k}, and \ref{fig:dp_averaged_k_pi}; Table~\ref{tab:dpz}). At $5~\mathrm{T}$ and $10~\mathrm{T}$ the lasting change is at most $3\%$ of the initial polarization, compared with up
to about one third for the $y$-polarized drive, i.e., about an order of
magnitude smaller. The response is small during the pulses as well,
not only afterwards. This is
not because the $x$-polarized field is weak. A semiclassical estimate
of the quasi-momentum excursion during the pulse,
$\delta k\,a=eE_0a/(\hbar\omega)$ [Eq.~\eqref{eq:dk-estimate}], gives between $0.3\pi$ and
$1.5\pi$, so
the electrons are driven over a large part of the Brillouin zone.
This suggests that, at this carrier frequency, the $x$-polarized
drive mainly moves the electrons in $k$ and transfers little
population between states of different spin. At $B=0$, $\langle\sigma_x\rangle$ and $\langle\sigma_z\rangle$ stay zero
and only $\langle\sigma_y\rangle$ oscillates, weakly: the motion along $x$ acts on the spin through
the term $\sigma_y\hat p_x$ of Eq.~\eqref{eq:HR-landau}, just as the
motion along $y$ acts through $\sigma_x\hat p_y$ and excites
$\langle\sigma_x\rangle$ for the $y$-polarized drive.

\emph{No phase dependence.} The double-pulse response of the
$x$-polarized drive does not depend on $\phi$
(Table~\ref{tab:dpz}). At $10~\mathrm{T}$, where the two pulses are
well separated, the change after two pulses is about twice the
single-pulse change: the two pulses act additively. At
$2.5~\mathrm{T}$ and $5~\mathrm{T}$ it is close to the
single-pulse value.

\vfill

\section{\label{sec:conclusion}Conclusion}

We have studied the spin dynamics of a Rashba quantum-ring chain in a
perpendicular magnetic field driven by picosecond THz pulses, with the
electrons described by a thermal Fermi-Dirac ensemble at
$T=4~\mathrm{K}$. The pulse acts on the orbital motion, and the Rashba
coupling transfers this motion to the spin.

For a $y$-polarized pulse with $\hbar\omega=E_2(0)-E_0(0)$, the main results are the following.
(i) At $5$ and $10~\mathrm{T}$ the pulse lowers $\langle\sigma_z\rangle$, and the lower value persists over the simulated time.
Minibands $0$ and $1$ carry opposite spin and respond in opposite
directions, so their changes partly cancel.
(ii) The effect is largest at the miniband node ($5~\mathrm{T}$),
where the two lowest minibands are nearly flat and the matched pulse is
longest: the polarization drops by about one third and then stays
constant. This follows from a simple rule for choosing the pulse
(carrier set at $k=0$, duration matched to the width of the lowest
miniband).
(iii) For two pulses $10~\mathrm{ps}$ apart, the relative phase
changes the drop of the polarization clearly only at the node, from
$0.089$ ($\phi=0$) to $0.113$ ($\phi=\pi$). There the matched pulse
is long ($\tau=4~\mathrm{ps}$), so the two pulses overlap and act as
one shaped pulse; for well-separated pulses ($2.5$ and $10~\mathrm{T}$)
the phase has little effect. Pulse shape is thus a second control
parameter besides the magnetic field.
(iv) At $10~\mathrm{T}$ a coherent spin precession survives the
average over the Brillouin zone, consistent with a maximum of the
spin splitting near which many $k$ states have nearly the same
splitting.
For the same pulse polarized along the chain ($x$-polarized), the
response is about an order of magnitude smaller.

The results point to a possible application. A THz electric pulse
  alone changes the spin polarization of the chain within a few
  picoseconds, without an oscillating magnetic field. This makes
  quantum-ring structures with Rashba spin-orbit coupling candidates for
  electric spin control. The static magnetic field sets the size of the
  response: for pulses chosen as here, it is largest at the miniband
  node.
  
  The model treats noninteracting electrons, one per ring, at low
  temperature and without spin relaxation. Within this model the
  changes persist until the end of the simulations. Including
  electron-electron interaction and spin relaxation is a natural next
  step; it will show how long the changes last.

\begin{acknowledgments}
This research was supported by the Higher Education and Science
Committee of RA under Grants No.~24AA-1C001 and 24LCG-1C004.
V.~Mughnetsyan acknowledges the support by the Higher Education and
Science Committee of RA under Grants No.~24WS-1C040.
Claude (Opus 5.5, Anthropic) was used to edit the language, to
verify that the numbers stated in the text agree with the simulation
results and that the cited papers are described correctly, and to
adjust the figures; the authors checked all results and
take full responsibility for the content.
\end{acknowledgments}

\section*{Author Declarations}

\subsection*{Conflict of Interest}
The authors have no conflicts to disclose.

\subsection*{Author Contributions}
\textbf{A.~Harutyunyan:} Conceptualization; Formal analysis;
Investigation; Methodology; Software; Visualization;
Writing - original draft; Writing - review \& editing.
\textbf{M.~Mansoury:} Methodology; Investigation;
Writing - review \& editing.
\textbf{V.~Mughnetsyan:} Conceptualization; Methodology;
Investigation; Writing - review \& editing.
\textbf{A.~Kirakosyan:} Conceptualization; Methodology;
Investigation.
\textbf{V.~Gudmundsson:} Conceptualization; Methodology;
Investigation.

\appendix
\section{Basis, Driving Field, and Dynamics}

\subsection*{Original Basis}
\label{sec:landau-gauge}

For a fixed quasi-momentum $\hbar k$, the stationary spinor
wavefunction is expanded in plane waves along the chain direction
and harmonic-oscillator states $\phi_n(y)$ in the transverse direction:
\begin{equation}
\psi_{j,k}(x,y)
=
\frac{1}{\sqrt a}
\sum_{n,G,s}
C_s^{(n,G),j,k}
e^{i(k+G)x}
\phi_n(y)\chi_s,
\label{eq:wavefunction-expansion}
\end{equation}
where $G=gn_x$, $n_x\in\mathbb Z$,
and $\chi_s$ is the spin wave function with $s=\uparrow,\downarrow$ denoting the spin component.
The coefficients $C_s^{(n,G),j,k}$ are obtained from
diagonalization of $H_0$.

The transverse coordinate and canonical momentum are represented as
\begin{equation}
y
=
\ell_0(b+b^\dagger),
\qquad
\hat p_y
=
-\frac{i\hbar}{2\ell_0}(b-b^\dagger).
\label{eq:y-ladder}
\end{equation}
where $l_0=(\hbar/eB)^{1/2}$ is the magnetic length and the ladder operators $b$ and $b^\dagger$ act on the oscillator states according to
\begin{equation}
b\phi_n(y)=\sqrt{n}\,\phi_{n-1}(y),
\qquad
b^\dagger\phi_n(y)
=
\sqrt{n+1}\,\phi_{n+1}(y).
\end{equation}

The normalized harmonic-oscillator functions are
\begin{equation}
\phi_n(y)
=
\frac{1}
{\sqrt{2^n n!\sqrt{\pi}\,\sqrt{2}\ell_0}}
e^{-\xi^2/2}
H_n(\xi),
\qquad
\xi=\frac{y}{\sqrt{2}\ell_0},
\label{eq:phi}
\end{equation}

where $H_n (\xi)$ are the Hermite polynomials.

\subsection*{Driving Field: Gaussian THz Pulses}
\label{sec:perturbation}

We consider spatially uniform electric fields with Gaussian temporal
envelopes; for an electron of charge $-e$, the length-gauge
interaction is Eq.~\eqref{eq:Ht-total}.

\subsubsection*{$y$-Polarized Electric Field}

For a single pulse (with $\tau =\tau_y$) [the first term of Eq.~\eqref{eq:Et-general}], the interaction with the $y$-polarized field is
\begin{equation}
H'^{(E,y)}(t)
=
eE_{0y}\,y\,
\cos(\omega_y t)
\exp\left(-\frac{t^2}{2\tau_y^2}\right).
\label{eq:HEy-time}
\end{equation}

Taking into account that 
\begin{equation}
y\,\phi_n(y)
=
\ell_0\sqrt{n+1}\,\phi_{n+1}(y)
+
\ell_0\sqrt{n}\,\phi_{n-1}(y),
\label{eq:y-basis-action}
\end{equation}

the dipole matrix element between stationary states with the same $k$ is
\begin{align}
y_{j'j}(k)
&\equiv
\langle\psi_{j',k}|y|\psi_{j,k}\rangle
\nonumber\\
&=
\sum_{n,G,s}
\ell_0
\Big[
\left(C_s^{(n+1,G),j',k}\right)^*
C_s^{(n,G),j,k}
\sqrt{n+1}
\nonumber\\
&\qquad\qquad+
\left(C_s^{(n-1,G),j',k}\right)^*
C_s^{(n,G),j,k}
\sqrt{n}
\Big].
\label{eq:y-eigen-contraction}
\end{align}

The corresponding interaction matrix element in the stationary
eigenbasis is
\begin{equation}
H'^{(E,y)}_{j'j}(k,t)
=
eE_{0y}y_{j'j}(k)
\cos(\omega_y t)
\exp\left(-\frac{t^2}{2\tau_y^2}\right).
\label{eq:HEy-eigen}
\end{equation}

For the double-pulse sequence, a second pulse with the same carrier
frequency and duration, delayed by $\Delta t$, with relative
amplitude $A_2$ and phase $\phi$, is added:
\begin{align}
H'^{(E,y)}_{2\mathrm{p}}(t)
={}&
eE_{0y}\,y
\Big[
\cos(\omega_y t)\,
e^{-t^2/(2\tau_y^2)}
\nonumber\\
&+
A_2\cos\!\big(\omega_y(t-\Delta t)+\phi\big)\,
e^{-(t-\Delta t)^2/(2\tau_y^2)}
\Big].
\label{eq:HEy-double}
\end{align}
Because
this interaction is also proportional to $y$, it preserves $k$, and
the equation of motion, Eq.~\eqref{eq:eom-y}, applies unchanged.

\subsubsection*{$x$-Polarized Electric Field}

For a single pulse (with $\tau = \tau_x$), the interaction with the $x$-polarized field is
\begin{equation}
H'^{(E,x)}(t)
=
eE_{0x}\,x\,
\cos(\omega_x t)
\exp\left(-\frac{t^2}{2\tau_x^2}\right).
\label{eq:HEx-time}
\end{equation}

For the unit cell centered at the origin, the corresponding
longitudinal position matrix element between plane-wave components is
defined by
\begin{equation}
\mathcal X_{G'Gk'k}
=
\frac{1}{a}
\int_{-a/2}^{a/2}
x\,
e^{-i(G'-G+k'-k)x}
\,\mathrm{d}x.
\label{eq:X-integral-general}
\end{equation}

Introducing
\begin{equation}
q=(k-k')+(G-G'),
\end{equation}
the integral becomes
\begin{equation}
\mathcal X_{G'Gk'k}
=
\frac{1}{a}
\int_{-a/2}^{a/2}
x\,e^{iqx}\,\mathrm{d}x.
\end{equation}

For $q\neq0$, direct integration gives
\begin{equation}
\mathcal X_{G'Gk'k}
=
i\left[
\frac{2\sin(qa/2)}{a q^2}
-
\frac{\cos(qa/2)}{q}
\right],
\qquad q\neq0.
\label{eq:X-general-result}
\end{equation}

For $q=0$ (which corresponds to $k=k'$ and $G=G'$:
\begin{equation}
\mathcal X_{G'Gk'k}=0,
\label{eq:X-qzero}
\end{equation}

The general matrix elements satisfy the Hermiticity relation
\begin{equation}
\mathcal X_{G'Gk'k}^{*}
=
\mathcal X_{GG'kk'},
\label{eq:X-hermiticity}
\end{equation}

and the matrix element between stationary states with
possibly different quasi-momenta is
\begin{align}
x_{j'k',jk}
&\equiv
\langle\psi_{j',k'}|x|\psi_{j,k}\rangle
\nonumber\\
&=
\sum_{n,s}
\sum_{G,G'}
\left(
C_s^{(n,G'),j',k'}
\right)^*
C_s^{(n,G),j,k}
\mathcal X_{G'Gk'k}.
\label{eq:x-eigen-contraction}
\end{align}

The corresponding interaction matrix element is
\begin{equation}
H'^{(E,x)}_{j'k',jk}(t)
=
eE_{0x}x_{j'k',jk}
\cos(\omega_x t)
\exp\left(-\frac{t^2}{2\tau_x^2}\right).
\label{eq:HEx-eigen}
\end{equation}

\subsection*{Pulse Spectrum and Choice of Pulse Parameters}
\label{sec:tuning-procedure}

The pulse parameters $(\omega_y,\tau_y)$ are chosen from the
miniband structure by the following rules.

\subsubsection*{Carrier Frequency and Width of the Lowest Miniband}

Two energy scales enter the $y$-polarized drive of
Eq.~\eqref{eq:HEy-time}. The carrier energy $\hbar\omega_y$ is set
to the vertical transition energy between the occupied lowest
miniband $j=0$ and the target miniband $j=2$ at the zone center,
\begin{equation}
\hbar\omega_y
=
E_{2}(k=0)-E_{0}(k=0).
\label{eq:carrier-energy}
\end{equation}
The $j=0\to j=1$ transition lies far
outside the pulse spectrum and is not driven. At $k=0$ the dipole
element $y_{20}$ vanishes at $2.5$~T ($5$~T); there the
transition from miniband $0$ goes to the nearby miniband $3$, which lies
$0.51$~meV ($0.42$~meV) above miniband $2$.

The width of the lowest miniband across the Brillouin zone,
\begin{equation}
\Delta E_0
=
\max_k E_0(k)-\min_k E_0(k),
\label{eq:ground-bandwidth}
\end{equation}
is used to fix the pulse duration: $\tau_y$ is chosen so that the
spectral width of the pulse equals $\Delta E_0$
[Eq.~\eqref{eq:matched-tau}].

\subsubsection*{Fourier Spectrum}

The temporal profile of the drive in Eq.~\eqref{eq:HEy-time} is
$g(t)=\cos(\omega_y t)\exp[-t^2/(2\tau_y^2)]$. Its Fourier transform,
$\hat g(\omega)=\int_{-\infty}^{\infty}g(t)\,e^{-i\omega t}\,\mathrm{d}t$,
is
\begin{equation}
\hat g(\omega)
=
\tau_y\sqrt{\frac{\pi}{2}}
\left[
e^{-(\omega-\omega_y)^2\tau_y^2/2}
+
e^{-(\omega+\omega_y)^2\tau_y^2/2}
\right].
\label{eq:ft-result}
\end{equation}
The tail of the peak at $-\omega_y$ shifts the maximum of the
positive-frequency peak to
\begin{equation}
\omega_{\mathrm{peak}}
\approx
\omega_y-2\omega_y e^{-2(\omega_y\tau_y)^2}.
\label{eq:peak-shift-approx}
\end{equation}
For our pulses $\omega_y\tau_y\ge7.6$ (Table~\ref{tab:drive}), so
the relative shift is below $10^{-49}$.

\subsubsection*{Spectral Width and Matched Pulse Duration}
\label{sec:matched-duration}

In the photon-energy variable $E=\hbar\omega$, the
positive-frequency peak of Eq.~\eqref{eq:ft-result} is
proportional to
$\exp[-(E-\hbar\omega_y)^2\tau_y^2/(2\hbar^2)]$. Its half-maximum
points satisfy
$(E_{1/2}-\hbar\omega_y)^2\tau_y^2/(2\hbar^2)=\ln2$, so the full
width at half maximum is
\begin{equation}
\Delta E_{\mathrm{FWHM}}
=
\frac{2\sqrt{2\ln2}\,\hbar}{\tau_y}
\approx
\frac{2.355\,\hbar}{\tau_y}.
\label{eq:fwhm-derivation}
\end{equation}
Since most electrons start in the lowest miniband ($j_0=0$,
$n_0=0.66$-$0.73$), we match
this width to the width of the lowest miniband,
$\Delta E_{\mathrm{FWHM}}=\Delta E_0$, which gives
\begin{equation}
\tau_y
=
\frac{2\sqrt{2\ln2}\,\hbar}{\Delta E_0}
\approx
\frac{2.355\,\hbar}{\Delta E_0}.
\label{eq:matched-tau}
\end{equation}

Applied to the widths of the lowest miniband in Fig.~\ref{fig:minibands},
Eq.~\eqref{eq:matched-tau} gives the durations listed in
Table~\ref{tab:drive}.

\begin{table}[b]
\caption{Pulse parameters at each magnetic field: carrier photon
energy $\hbar\omega$, carrier frequency $\omega/2\pi$, and duration
$\tau$. $\omega\tau / 2 \pi$ measures how many carrier
oscillations the pulse contains. The same pulses are used for the $y$-
and $x$-polarized drives, with $E_0=6\times10^5~\mathrm{V/m}$ in all runs.}
\label{tab:drive}
\begin{ruledtabular}
\begin{tabular}{lcccc}
 & \multicolumn{2}{c}{carrier} & & \\
\cline{2-3}
$B$ (T) & $\hbar\omega$ (meV) & $\omega/2\pi$ (THz) & $\tau$ (ps) & $\omega\tau$ \\
\hline
$0$   & $25.18$ & $6.088$ & $0.356$ & $13.6$ \\
$2.5$ & $20.89$ & $5.051$ & $0.512$ & $16.2$ \\
$5$   & $14.00$ & $3.385$ & $3.995$ & $85.0$ \\
$10$  & $5.33$  & $1.290$ & $0.938$ & $7.6$ \\
\end{tabular}
\end{ruledtabular}
\end{table}

\subsection*{Equation of Motion}
\label{sec:eom}

The equation of motion, Eq.~\eqref{eq:eom-general}, has different
structures for the two electric-field polarizations.

\subsubsection*{$y$-Polarized Drive}

For the $y$-polarized drive, the amplitudes at each $k$ evolve
independently. With the transition frequency
$\omega_{j'j}(k)=(E_{j',k}-E_{j,k})/\hbar$, the equation of motion is
\begin{align}
i\hbar\dot c_{j',k}(t)
={}&
eE_{0y}
\cos(\omega_y t)
\exp\left(-\frac{t^2}{2\tau_y^2}\right)
\nonumber\\
&\times
\sum_j
y_{j'j}(k)
e^{i\omega_{j'j}(k)t}
c_{j,k}(t).
\label{eq:eom-y}
\end{align}

\subsubsection*{$x$-Polarized Drive}

For the $x$-polarized drive, the equation of motion for
$c_{j',k'}(t)$ contains a sum over the initial
quasi-momentum $\hbar k$:
\begin{align}
i\hbar\dot c_{j',k'}(t)
={}&
eE_{0x}
\cos(\omega_x t)
\exp\left(-\frac{t^2}{2\tau_x^2}\right)
\nonumber\\
&\times
\sum_k\sum_j
x_{j'k',jk}
e^{i\omega_{j'k',jk} \cdot t}
c_{j,k}(t),
\label{eq:eom-x}
\end{align}
with $\omega_{j'k',jk}$ defined after Eq.~\eqref{eq:eom-general}.

Unlike the $y$-polarized case, the $x$-polarized dynamics therefore
cannot be propagated independently for each $k$.

\subsubsection*{Semiclassical Estimate of the Quasi-Momentum Excursion}

To estimate how far the $x$-polarized pulse moves the electrons in
$k$, we use the semiclassical equation of motion of a Bloch electron,
\begin{equation}
\hbar\frac{dk}{dt}=-eE_{0x}\cos(\omega_x t)
\exp\left(-\frac{t^2}{2\tau_x^2}\right).
\label{eq:semiclassical-k}
\end{equation}
Integrating by parts gives
\begin{equation}
k(t)-k_0\approx-\frac{eE_{0x}}{\hbar\omega_x}
\exp\left(-\frac{t^2}{2\tau_x^2}\right)\sin(\omega_x t).
\label{eq:k-excursion}
\end{equation}
The quasi-momentum oscillates at the carrier frequency with the
amplitude $(eE_{0x}/\omega_x)\exp[-t^2/(2\tau_x^2)]$. At the
center of the pulse ($t=0$) this amplitude is $\delta k=eE_{0x}/\hbar\omega_x$,
or, in units of $1/a$,
\begin{equation}
\delta k\,a=\frac{eE_{0x}a}{\hbar\omega_x}.
\label{eq:dk-estimate}
\end{equation}
With $eE_{0x}a=25.2~\mathrm{meV}$ and the photon energies of
Table~\ref{tab:drive}, $\delta k\,a=0.32\pi$-$1.50\pi$ for
$B=0$-$10~\mathrm{T}$, a large part of the Brillouin zone ($2\pi$).

\subsection*{Initial Condition}

The initial state is specified in the stationary basis.
For an initial stationary state $(j_0,k_0)$,
\begin{equation}
c_{j,k}(t_i)
=
e^{iE_{j_0,k_0}t_i/\hbar}
\delta_{j,j_0}
\delta_{k,k_0}.
\label{eq:initial-condition}
\end{equation}
The phase factor is global and is set to 1 in the calculation, which
starts at $t_i=-5\tau$.

\subsection*{Observables}

For a state evolved from the initial Bloch state $(j_0,k_0)$, the
spin expectation values are
\begin{equation}
\langle\sigma_\mu (t)\rangle^{(j_0,k_0)}
=
\langle\Psi(t)|
\sigma_\mu
|\Psi(t)\rangle,
\qquad
\mu=x,y,z.
\label{eq:spin-general}
\end{equation}

With the stationary-state expansion this becomes
\begin{align}
\langle\sigma_\mu (t)\rangle^{(j_0,k_0)}
&=
\sum_{j',k'}
\sum_{j,k}
c_{j',k'}^*(t)
c_{j,k}(t)
\nonumber\\
&\quad\times
e^{i(E_{j',k'}-E_{j,k})t/\hbar}
\langle\psi_{j',k'}|
\sigma_\mu
|\psi_{j,k}\rangle.
\label{eq:spin-eigenbasis-general}
\end{align}

Because $\sigma_\mu$ does not act on the orbital coordinate, its
matrix elements between Bloch states are diagonal in $k$,
\begin{equation}
\langle\psi_{j',k'}|
\sigma_\mu
|\psi_{j,k}\rangle
\propto
\delta_{k'k}.
\end{equation}
Thus, although the $x$-polarized field mixes different $k$, only
$k'=k$ terms contribute. For the initial state $(j_0,k_0)$,
\begin{align}
\langle\sigma_\mu (t)\rangle^{(j_0,k_0)}
&=
\sum_{k}
\sum_{j,j'}
c_{j',k}^{(j_0,k_0)*}(t)\,
c_{j,k}^{(j_0,k_0)}(t)
\nonumber\\
&\quad\times
e^{i(E_{j',k}-E_{j,k})t/\hbar}
\langle\psi_{j',k}|
\sigma_\mu
|\psi_{j,k}\rangle.
\label{eq:spin-single-trajectory}
\end{align}

For an ensemble of initial states with weights $w_{j_0,k_0}$, the
average spin polarization is
\begin{align}
\langle\sigma_\mu (t)\rangle
&=
\sum_{j_0,k_0}
w_{j_0,k_0} \langle\sigma_\mu (t)\rangle^{(j_0,k_0)}
\nonumber\\
&=
\sum_{j_0,k_0}
w_{j_0,k_0}
\sum_{k}
\sum_{j,j'}
c_{j',k}^{(j_0,k_0)*}(t)\,
c_{j,k}^{(j_0,k_0)}(t)
\nonumber\\
&\quad\times
e^{i(E_{j',k}-E_{j,k})t/\hbar}
\langle\psi_{j',k}|
\sigma_\mu
|\psi_{j,k}\rangle.
\label{eq:bloch-average-general}
\end{align}

For the $y$-polarized drive, $c^{(j_0,k_0)}_{j,k}\propto\delta_{k,k_0}$, so
\begin{align}
\langle\sigma_\mu (t)\rangle
&=
\sum_{j_0,k_0}
w_{j_0,k_0}
\sum_{j,j'}
c_{j',k_0}^{(j_0,k_0)*}(t)\,
c_{j,k_0}^{(j_0,k_0)}(t)
\nonumber\\
&\quad\times
e^{i(E_{j',k_0}-E_{j,k_0})t/\hbar}
\langle\psi_{j',k_0}|
\sigma_\mu
|\psi_{j,k_0}\rangle.
\label{eq:bloch-average-y}
\end{align}

The weights are the thermal occupations of the initial states,
\begin{equation}
w_{j_0,k_0}
=
\frac{1}{N_{k}}\,
f_{\mathrm{FD}}\!\left(E_{j_0,k_0}\right),
\qquad
f_{\mathrm{FD}}(E)
=
\frac{1}{e^{(E-E_F)/k_BT}+1},
\label{eq:fermi-weights}
\end{equation}
where $N_k$ is the number of $k$ points and $E_F$ the Fermi level. Each $j_0$ is a spin-resolved state, so every
$(j_0,k_0)$ holds at most one electron. With this normalization
$\langle\sigma_\mu\rangle$ is the spin polarization per unit cell, and
$E_F$ is fixed by $\sum_{j_0,k_0}w_{j_0,k_0}=1$ (one electron per
ring), counting all 20 minibands. Only $j_0=0$-$3$ are used as initial
states; at $4~\mathrm{K}$ only $j_0=0$ and $1$ are
occupied. The occupation of miniband $j$ is
\begin{equation}
n_j=\sum_{k_0}w_{j,k_0},
\label{eq:level-occupation}
\end{equation}
which gives $n_0=0.66$, $0.66$, $0.67$, $0.73$ and $n_1=0.34$, $0.34$,
$0.33$, $0.27$ at $B=0$, $2.5$, $5$, and $10~\mathrm{T}$. Because the
electrons are noninteracting and the drive is a one-body operator,
each initial state evolves independently and keeps its weight;
relaxation is not included.

The spin-polarization vector is then
\begin{align}
\langle\boldsymbol\sigma(t)\rangle
&=
\left(
\langle\sigma_x(t)\rangle,
\langle\sigma_y(t)\rangle,
\langle\sigma_z(t)\rangle
\right),
\nonumber\\
\langle\sigma_\mu (t)\rangle
&=
\frac{1}{N_{k}}
\sum_{j_0,k_0}
f_{\mathrm{FD}}\!\left(E_{j_0,k_0}\right)
\langle\sigma_\mu (t)\rangle^{(j_0,k_0)}.
\label{eq:bloch-vector}
\end{align}

\vspace{2\baselineskip}

\end{document}